\documentclass[epsf]{article}
\usepackage{graphicx}
\usepackage{epstopdf}
\usepackage{pdfpages}
\usepackage{amsmath}
\usepackage{booktabs}
\usepackage{multirow}
\usepackage{url}
\usepackage[authoryear,round]{natbib}

\newcommand{\bbeta}{{\mbox {\boldmath$\beta$}}}

\newcommand{\epsi}{\varepsilon}

\newcommand{\bX}{\mbox {\bf X}}

\newcommand{\beqn}{\begin {equation}}
\newcommand{\eeqn}{\end {equation}}
\newcommand{\beqa}{\begin {eqnarray}}
\newcommand{\eeqa}{\end {eqnarray}}

\newcommand{\bvbt}{\begin{verbatim}}
\newcommand{\benu}{\begin{enumerate}}
\newcommand{\eenu}{\end{enumerate}}
\newcommand{\bver}{\begin{verbatim}}

\newcommand{\nn}{\nonumber}
\makeatletter
\input{rotate}\newbox\rotbox
{\par\vskip\z@\egroup \rotl\rotbox \end{table}}
\makeatother
\newdimen\x \x=1.5mm

\begin{document}
\baselineskip=15pt
\title{Overlap calibration weights for optimal treatment comparison}

\author{Jixian Wang\\
Bristol Myers Squibb}

\maketitle
\begin{abstract}
Calibration weighting has been used to adjust for covariate differences in, eg, indirect comparisons which compare two treatments in two different populations. The efficiency of this adjustment greatly depends on the difference in the populations.  The same issue also occurs in propensity score (PS) adjustments, when the PS of the two populations lacks overlap.  Recently, PS based overlap weights have been proposed to mitigate this issue.  We propose overlap calibration weights with properties similar to the PS based overlap weights. Instead of weighting one population to match another population, we propose to weight subjects in both populations so that the weighted covariates are balanced to reduce the variability in the weights and consequently the weighted estimator of treatment difference. We consider two commonly used calibration distances, mean squares and the entropy, and derive the weights and algorithms for their calculation.  With entropy distance, we derive a simple relationship between the estimates of the overlap calibration weights and the PS based overlap weights.  We also propose methods of variance estimation for our approach.  We also conducted a simulation study to examine the properties of the proposed approaches, compared with the ordinary calibration weights and overlap PS weights.

\end{abstract}


\section{Introduction}

A central task in causal inference is to estimate the effect of a treatment on an outcome of interest. When treatment is not assigned at random --- as in observational studies, single-arm trials compared against external controls, or indirect comparisons between separate trials --- the groups being compared may differ systematically in their observed covariates, and any such imbalance confounds a naive comparison of outcomes. This confounding must be adjusted for, and weighting methods are among the most common tools for doing so. Typical applications are estimation of causal effects in observational studies \citep{ros87}, in sample surveys and panel data with unit non-response \citep{robins94}, and in regression settings with missing or mismeasured covariates \citep{hirano03}. Weighting is attractive in part because it does not require explicitly modeling the outcome \citep{ros87}, so that weights can be constructed at the design stage of a study, before outcomes are examined, which helps preserve the objectivity of the study and the validity of its subsequent tests \citep{rub08,ros10}.

When adjustment proceeds via an explicit model for treatment assignment, the relevant quantity is the propensity score (PS), the probability of receiving the active treatment given the observed covariates \citep{ros83}. Weighting subjects by the inverse of their (estimated) PS, so that both the treated and the control group come to represent the same combined population, leads to the inverse probability weighting (IPW) estimator of the treatment effect \citep{hirano03}. IPW is intuitive and, under a correctly specified PS model, consistent, but it can behave poorly in finite samples, particularly when the treated and control populations are rather different: subjects with an estimated propensity close to zero or one receive very large weights, and a handful of such subjects can dominate the estimator and inflate its variance \citep{kang07}. To mitigate this, \citet{li18} proposed overlap weights (OW), which  are bounded above by one, hence the resulting estimator is far more stable.  The idea can be traced back to \cite{crump2009dealing}.  The price is that the estimand is no longer the average treatment effect in the treated, the controls, or the whole population, but the treatment effect in an implicitly defined, overlap-weighted population --- a population that, in a randomized trial, closely approximates the trial population itself.   Despite this change of estimand, \citet{zeng21} showed that overlap weighting can outperform IPW, augmented IPW and ANCOVA even when used to adjust randomized trials for chance covariate imbalance.  

Even when the PS model is correctly specified, balance in covariate means across groups holds only in expectation, and appreciable imbalance can remain in any particular sample, especially when the sample is small or the covariates are sparse \citep{zubizarreta11}. An alternative is to weight subjects so that a chosen set of covariate functions is balanced directly between the groups, without ever fitting a propensity model. This idea has its roots in sample survey methodology, where it is known as calibration weighting: weights are chosen to satisfy exact or approximate moment-balance constraints against a known target, such as a population total available from an external source \citep{Dev92}. Modern versions minimize a measure of the dispersion of the weights subject to such balance constraints, which improves the stability of the resulting estimator; examples include entropy balancing \citep{hai11}, stable balancing weights \citep{zub15}, empirical balancing calibration weighting \citep{chan16}, and a number of related methods \citep{zha17,wong18,zhao18,hellerstein99,imai14,athey18,hirshberg18,yiu18}. In health technology assessment, essentially the same idea --- reweighting individual patient data from one trial so that its covariate means match published aggregate covariate summaries from a comparator trial --- is known as matching-adjusted indirect comparison (MAIC) \citep{sig10,sig12}. MAIC has become a standard tool for comparative-effectiveness submissions when no direct head-to-head trial exists \citep{phi16,phi18,ema18}, and its statistical properties, including its equivalence to entropy balancing, have been studied by \citet{phi20} and \citet{che20}.

The problem of extreme weights may also occur in calibration weighting.  In this paper, we propose an overlap calibration weighting approach with some similarity to overlap PS weighting, and make three contributions: 
1) We propose an overlap calibration weighting approach minimizing both entropy and squared distances, compare our approach using the entropy distance with overlap PS weighting, and derive a simple relationship showing that our target estimand is closer to the average treatment effect than that of overlap PS weighting;  2) We propose a model-independent variance estimator for our proposed estimator and examine its performance with simulation; 3) We conducted a simulation study comparing our overlap calibration weights and their ordinary (one-sided) counterparts against the overlap PS weights of \citet{li18}, across several scenarios --- including unequal arm sizes, higher covariate dimension, and a misspecified propensity model --- validated the two variance estimators against their empirical performance, and illustrated all three weighting schemes on the right heart catheterization data of \citet{li18}.   The next section introduces the framework of causal effect estimation and overlap PS weights.  Section 3 introduces calibration weights for covariate balancing, and proposes overlap calibration weights in a general form and using entropy and squared distances.  Section 4 examines their asymptotic properties, including a simple relationship between our proposed approach and overlap PS weights in some special scenarios.  A model-independent variance estimator was proposed in Section 5, followed by a simulation study in Section 6 and a real-data application in Section 7. Details of implementation are presented in the Appendix. 

\section{Causal effect and propensity score based weighting approaches}
To specify the causal estimand of interest, we take the Neyman-Rubin framework \citep{ney23,rub74}  and assume that $Y_i, Z_i,X_i, i=1,..., n$ are observed outcome, treatment indicator and covariates of subject $i$.  $Y_i(z)$ is the counterfactual result of treatment $z, z=1$ for test treatment and $z=0$ for control, with $n_1$ and $n_0$ subjects, respectively. Denote $E(Y_i(z))=\mu_z$ and $\Delta_i=Y_i(1)-Y_i(0)$, the average treatment effect can be written as
    \begin{equation}
     \Delta=\mu_1-\mu_0 = E(\Delta_i)
     \label{delta}
    \end{equation}
where the expectation is taken over the population of interest. The goal is to estimate $\Delta$.  $\Delta_i$ may be a function of $X_i$, hence we denote the dependence by $\Delta(X_i) =E( \Delta_i|X_i)$ and we have $\Delta=E(\Delta(X_i))$. 

In observational studies $Z_i$ is not randomized. To estimate $\Delta$  the following three assumptions are standard:
\begin{itemize}
    \item The observed outcome can be written as $Y_i=Z_i Y_i(1)+ (1-Z_i) Y_i(0)$, 
    \item $P(Z_i=t|X_i,Y(0),Y(1))=P(Z_i=t|X_i)>0$ for any covariates $X_i$ 
\end{itemize}
where for the second one, we assume that there are no unobserved confounders and $P(Z_i=t|X_i)$ is known PS. 
Based on these assumptions, a classical adjustment method is IPW. Let $p_i=P(Z_i=1|X_i)$, we weight treated subjects by $p^{-1}_i$ and control subjects by $(1-p_i)^{-1}$ and use 
\begin{equation}
 \hat    \Delta_{ipw} =\sum_{i=1} Y_i Z_i/p_i - \sum_{i=1} Y_i (1-Z_i)/(1-p_i)
 \label{ipw}
\end{equation}
where $p_i$ can be estimated by fitting a logistic regression to $Z_i, X_i$.   When treatment heterogeneity exists, it is the estimator of the average treatment effect (ATE), that is, the effect within the whole population. It can be modified to estimate the effects among the treated subjects (ATT) and among the control subjects (ATU). Although $\hat \Delta_{ipw}$ is a consistent estimator under some conditions \citep{hirano03}, extremely large weights often make it unstable when the sample size is small. 

To mitigate the unstable weights, \citet{li18} proposed to use OW.  The weight is $1-p_i$ when $Z_i=1$ and $p_i$ when $Z_i=0$.  It is clear that the weights are bounded above by 1 so one can expect lower variability in the weighted estimator like (\ref{ipw}). The costs to pay, however, is that the weighted estimator is not for any of the three previously defined estimands, ATE, ATT and ATU. Its corresponding estimand is the treatment effect in a weighted population between the treated and control populations. Although one sees no obvious motivation for using PS adjustment,  \citet{zeng21} showed surprising result that an overlap weighted estimator performed the best among the IPW, augmented IPW and ANCOVA estimators. Furthermore, the weighted population is still approximately the RCT population. One reason behind the good performance of OW is that it balances linear functions of the covariates in the PS model.

An alternative approach to IPW and its variants is covariate balancing that, instead of the inverse PS weight, we weight the samples to balance $X_i$ (and functions of it).  The choice of what to balance may depend on the outcome model, but its validation is robust to specific models.  Consider a simple additive model:
\begin{equation}
    Y_i=\Delta Z_i +\gamma^T X_i +\epsilon_i
\end{equation}
where $\epsilon_i$ is a zero-mean error term, but $Z_i$ may depend on $X_i$. With this model, treatment effect is a constant, as parameterized in the model.  

When the outcome model is 
\begin{equation}
Y_i=\gamma_{Z_i}^T X_i+\epsi_i,    
\end{equation}
where we assume that $X_i$ includes an intercept, the estimand is 
\begin{equation}
   \Delta= (\gamma_1-\gamma_0)^T E(X_i)
\end{equation}
where the expectation is over the target population, hence $\Delta$ is population dependent.  More generally we may assume that
\begin{equation}
Y_i=g_{Z_i}(X_i,\gamma)+\epsi_i,    
\end{equation}
and the estimand is
\begin{equation}
   \Delta=  E(g_1(X_i,\gamma)-g_0(X_i,\gamma))
\end{equation}
For linear models, it is sufficient to balance $X_i$ regardless of the coefficients. For general models, balancing is more complex since $g_z(X_i,\gamma)$ depends on parameters to be estimated. There is a vast literature on how to balance when a nonlinear outcome model is assumed, in particular in the area of sample survey, e.g., \cite{wu01}, in which this method is also known as calibration.  This is, however, not the focus of this work.  Here we focus on the overlap calibration weights, which apply to general types of models and balancing approaches for them.

\section{Overlap calibration weights}
Following the work in \citet{li18} and \citet{zeng21}, we believe that calibration weights that aim to minimize variability in the weight rather than to represent a specific population  may also have good performance. Due to the calibration weighting framework, it is not easy to follow the approach for OW in \citet{li18} where they identified the common and population specific parts of the distribution of $X_i$ and construct OW based on the common part.  We propose to modify the criteria for weight calculation including weights in both treated and control subjects. Similarly to OW, our approach can be used for both observational studies as well as RCTs, but we focus on the former here.  

The standard calibration weighting approach \citep{Dev92} is to find weights $w_i$ as a solution to the following problem: 
\begin{align}
     \min_w  &\sum_{i=1}^n D(w_i,d_i) \nn\\
    \mbox{subject to:} & \sum_{i=1}^n w_i X_i=\bar{X}_0 
    \label{gence}
\end{align}
where $D(w_i,d_i)$ is the distance between $w_i$ and a design weight $d_i$, which can be replaced by a constant in our context, $\bar{X}_0$ is the mean of covariates in the target population.  

To adapt this approach without specifying the target population, we propose to find weights as the solution of 
\begin{align}
     \min_w &\sum_{i=1}^n D(w_i,d_i) \nn\\
    \mbox{subject to:} & \sum_{i=1}^n Z_i w_i X_i=\sum_{i=1}^n (1-Z_i) w_i X_i ,
    \label{overlap}
\end{align}
that is, the weighted covariate means are balanced between the two treatment groups.  To see why we call these weights overlap calibration weights, consider a direct application of (\ref{gence}) to weight the treated subjects to match the control population. To this end, we use $\bar{X}_0$ as the mean over the control population to determine $w_i$ for the treated only.  This is equivalent to setting the weights for the controls as a constant. One may also set the treated population as the target and determine only the weights of the controls.  The third alternative is, as proposed in \citet{chan16}, to match both sides of (\ref{overlap}) to $\sum_{i=1}^n X_i/n$.  Each way will result in a higher total distance than in (\ref{overlap}), as some weights are fixed, or in the third alternative, one more constraint is added.  The weights determined by (\ref{overlap}) balance covariates in a hypothetical population with the maximum overlap.  See \citet{li18} for a more in-depth discussion.   

First, we consider entropy balanced weights with distance $w_i \log w_i$.  Entropy balancing with a fixed target population has been widely used and has some desirable properties \citep{zha17}. Here we are aiming at balancing the two groups with minimum dispersion, that is, to find $w_i$ by solving
\begin{align}
     \max_w  & - \sum_{i=1}^n w_i \log(w_i) \nn\\
    \mbox{subject to:} & \sum_{i=1}^n Z_i w_i X_i=\sum_{i=1}^n (1-Z_i) w_i X_i  \nn\\
      & \sum_{i=1}^n  Z_i  w_i=1\nn\\
      & \sum_{i=1}^n (1-Z_i) w_i=1
      \label{ebal}
\end{align}
where the last two constraints are to ensure the balance in overall weights between the two treatment groups.   To solve (\ref{ebal}) we use the Lagrange multipliers $\beta$ (balance constraint), $\kappa_1,\kappa_0$ (the two normalization constraints; we use $\kappa_1,\kappa_0$ rather than $\mu_1,\mu_0$ to avoid clashing with the causal parameters $\mu_1=E\{Y_i(1)\}$, $\mu_0=E\{Y_i(0)\}$ from Section 2):
\begin{align}
    L(w_i,\beta,\kappa_1,\kappa_0)=& - \sum_{i=1}^n w_i \log(w_i) + \beta^T \sum_{i=1}^n w_i (Z_i X_i- (1-Z_i) X_i) +\kappa_1 (\sum_{Z_i=1}^n  w_i-1) +\kappa_0 (\sum_{Z_i=0}^n  w_i-1)\nn\\
     & =- \sum_{i=1}^n w_i \log(w_i) + \sum_{i=1}^n w_i \beta^T X_i^* +\kappa_1 (\sum_{Z_i=1}  w_i-1) +\kappa_0 (\sum_{Z_i=0}  w_i-1)
\end{align}
where $X_i^*=(2 Z_i-1)X_i$.  Taking the derivative and set to zero we have
\begin{equation}
-\frac{\partial L}{\partial w_i}=-1-\log w_i +\beta^T X_i^* +Z_i \kappa_1 +(1-Z_i) \kappa_0=0
\end{equation}
which leads to 
\begin{equation}
    w_i=\exp(-1+\beta^T X_i^* +Z_i \kappa_1 +(1-Z_i)\kappa_0)
    \label{wei1}
\end{equation}

For fixed $i$, maximizing $-w_i\log w_i+w_is_i$ over $w_i>0$, where $s_i:=\beta^TX_i^*+Z_i\kappa_1+(1-Z_i)\kappa_0$, is exactly the Legendre--Fenchel transform \citep{rockafellar70} of the negative-entropy function $\phi(w)=w\log w$ evaluated at $s_i$: $\sup_{w>0}\{ws_i-w\log w\}=\phi^*(s_i)=e^{s_i-1}$, attained at $w=e^{s_i-1}$, which reproduces (\ref{wei1}) and, crucially, shows that the maximized value equals the optimal weight itself, $\phi^*(s_i)=w_i$. Substituting this into $L$ and summing over $i$ gives the dual function
\begin{equation}
    L(\beta,\kappa_1,\kappa_0)= \sum_{i=1}^n w_i -\kappa_1-\kappa_0
    \label{Lag2}
\end{equation}
Then taking derivatives with respect to $\beta$ yields equations
\begin{equation}
    \frac{\partial L}{\partial \beta}=\sum_{i=1}^n w_i X_i^*=0.
    \label{EE}
\end{equation}
$\kappa_0$ and $\kappa_1$ can be solved directly given $\beta$ from $\partial L/\partial \kappa_1=\sum_{Z_i=1}w_i-1=0$ and $\partial L/\partial \kappa_0=\sum_{Z_i=0}w_i-1=0$:
\begin{align}
    \kappa_1= &1-\log (\sum_{Z_i=1} \exp(\beta^T X_i)  \nn\\
    \kappa_0= &1-\log (\sum_{Z_i=0} \exp(-\beta^T X_i).  
\end{align}
Replacing $\kappa_1$ and $\kappa_0$ in (\ref{wei1}) with the above, we have
\begin{equation}
    w_i=\left \{ \begin{array}{ll}
        \exp[\beta^T X_i-\log(\sum_{Z_i=1} \exp(\beta^T X_i))] , & Z_i=1  \\
         \exp[-\beta^T X_i-\log(\sum_{Z_i=0} \exp(-\beta^T X_i))] , & Z_i=0
    \end{array} \right.
    \label{wfinal}
\end{equation}
With this $w_i$, we determine $\beta$ by solving the dual problem without constraints. Profiling $\kappa_1,\kappa_0$ out of (\ref{Lag2}) --- using the fact that, at their optimal values, $\sum_{Z_i=1}w_i=\sum_{Z_i=0}w_i=1$ exactly, so $\sum_{i=1}^n w_i\equiv 2$ regardless of $\beta$ --- gives
\begin{equation}
    \min_\beta L(\beta)=\log\Big(\sum_{Z_i=1} \exp(\beta^T X_i)\Big)+\log\Big(\sum_{Z_i=0} \exp(-\beta^T X_i)\Big)
    \label{dualbeta}
\end{equation}
whose gradient, $\sum_{Z_i=1}w_iX_i-\sum_{Z_i=0}w_iX_i=\sum_{i=1}^n w_iX_i^*$, reproduces (\ref{EE}) and confirms (\ref{dualbeta}) is the correct unconstrained objective in $\beta$ alone --- a sum of two log-sum-exp terms, one per arm, generalizing the classical one-sided entropy-balancing dual, $\log(\sum_i \exp(-\beta^TX_i))+\beta^T\bar X_0$ to the case where both arms are free.

In practice, one can replace the last two constraints in (\ref{ebal}) by
\begin{align}
    \sum_{i=1}^n  Z_i  w_i - \sum_{i=1}^n  (1-Z_i)  w_i &=0\nn\\
     \sum_{i=1}^n w_i &=2
      \label{ebal2}
\end{align}
The first one can be included in $X_i$ in the first constraint in (\ref{ebal}) by adding an intercept, while the second one can be satisfied by normalizing the weights. This leads to a problem of minimizing $L(\beta)=\sum_{i=1}^n \exp(\beta^T X_i^*)$. Therefore, although the elements of $\beta$ increases by 1, the object function is much simplified. For numerical stability, we often minimize $\log(L(\beta))$.

With $w_i$s determined, the treatment effect in the weighted population can be estimated by
\begin{equation}
    \hat \Delta=\sum_{i=1}^n w_i (2 Z_i-1) Y_i.
    \label{estcb}
\end{equation}
Until now we have not formally specified the estimand $\Delta$, as the population depends on the weight.  When the outcome model is linear $Y_i=\gamma_{Z_i}^T X_i+\epsi_i$, where we assume that $X_i$ includes an intercept, the estimand is 
\begin{equation}
    (\gamma_1-\gamma_0)^T E(w_i X_i)
\end{equation}
Although $E(w_i X_i)$ is not pre-specified, it is well characterized  empirically by the weighted summary statistics $\sum_{Z_i=1} w_i X_i$.  For example, $\sum_{Z_i=1} w_i X_i$ may indicate a population with mean age 71 years and male proportion 62\%, and treatment effect in the population is a meaningful causal estimand, if mean age and gender proportion are sufficient to specify treatment effect in the population.  

Next, we consider the same approach using the squared distance. Specifically, we determine the weights by 
\begin{align}
     \min_w & \sum_{i=1} Z_i (w_i-1/n_1)^2 + \sum_{i=1} (1-Z_i) (w_i-1/n_0)^2\nn\\
    \mbox{subject to:} & \sum_{i=1}^n Z_i w_i X_i=\sum_{i=1}^n (1-Z_i) w_i X_i,\nn\\
     & \sum_{i=1}^n Z_i w_i=1, \sum_{i=1}^n (1-Z_i) w_i=1
      \label{ebalsq}
\end{align}
This leads to closed form weights
\begin{equation}
    w_i=\left \{ \begin{array}{cc}
        n_1^{-1}-\beta^T (X_i-\bar{X}_1), & Z_i=1  \\
         n_0^{-1}+\beta^T (X_i-\bar{X}_0), & Z_i=0
    \end{array} \right.
\end{equation}
where $\bar{X}_z=\sum_{Z_i=z} X_i/n_z$ and, solving the Lagrangian stationary conditions and substituting into the balance constraint,
\begin{equation}
    \beta= (S_1 +S_0)^{-1}(\bar X_1-\bar X_0)
    \label{betaLS}
\end{equation}
where $S_z= \sum_{Z_i=z} (X_i-\bar{X}_z) (X_i-\bar{X}_z)^T$ is the (uncentered-target, centered-covariate) within-arm sum-of-squares matrix.  $\Delta$ is still estimated as \eqref{estcb}, however, although the weights by minimizing squared distance are simple, there is no easy way to compare with the properties of PS based overlap weights. 

This approach has the undesirable property of potential negative weights.  To overcome this problem and also make the weights more stable, \citet{zub15} added constraints $w_i \ge 0$, but allowed a small unbalance. To apply this approach, we can replace the constraints with
\begin{equation}
    |\sum_{i=1}^n Z_i w_i X_i-\sum_{i=1}^n (1-Z_i) w_i X_i| \le \delta
    \label{ineq}
\end{equation}
where the vector $\delta$ can be determined by the importance or tolerability of each covariate.  With this modification,  $w_i$ does not have a closed form.  Nevertheless, This is a quadratic problem with linear constraints and can be solved efficiently.  

\section{Asymptotic properties}
\label{sec:asymp}

We now examine the asymptotic behaviour of $\hat\Delta$ under each of the two overlap weighting schemes: for the entropy weights, what population the weighted difference $\hat\Delta$ actually estimates; and for the squared-distance weights, the condition under which it is not merely consistent but semiparametrically efficient.

\subsection{Estimand of the entropy weights}

Similar to the results in \citet{li18}, the estimand $\hat \Delta$ targets is well-defined when the log-odds of PS $e_i \equiv e(X_i) \equiv P(Z=1|X_i)$ is a linear function of $X_i$. Write $w_i=C_1 q_i$ when $Z_i=1$ and  $w_i=C_0 q_i^{-1}$ when $Z_i=0$, where $q_i=\exp(\beta^T X_i)$ and denote $F_z(.), z=0,1$ and $F(.)$ as the distributions for $Z_i=0, 1$ and the whole population, respectively.  We assume the following limits exist
\begin{align}
    n_1^{-1} \sum_{i=1}^n Z_i q_i & \rightarrow C_1\nn\\ 
     n_0^{-1} \sum_{i=1}^n (1-Z_i) q_i^{-1} & \rightarrow C_0\label{c12} 
\end{align}

Taking expectation on (\ref{EE}) and let $n \rightarrow \infty$,
\begin{align}
     & \int X_i C_1^{-1} q_i dF_1(X_i)-\int X_i C_0^{-1} q_i^{-1} d F_0(X_i)  \nn\\
     =& \int X_i C_1^{-1} P_1^{-1} q_i e_i dF(X_i)-\int X_iC_0^{-1} P_0^{-1}q_i^{-1} (1-e_i) d F(X_i)\nn\\
     =& \int X_i(C_1^{-1} P_1^{-1} q_i e_i- C_0^{-1}  P_0^{-1} q_i^{-1} (1-e_i)) d F(X_i) =0
\end{align}
where $P_z=P(Z=z), z=0,1$ and we assume $n_z/n \rightarrow P_z $.
With some technical conditions on $F(X)$, for the last equation to hold, we need $C_1^{-1} P_1^{-1} q_i e_i- C_0^{-1}  P_0^{-1} q_i^{-1} (1-e_i)=0$, and we show that this equation holds when 
$q_i = \sqrt{(1-e_i)/e_i}$.  Taking this back to \eqref{c12}, we have, e.g., 
\begin{equation}
    C_1=\int q_i \, dF_1(X)=\int \sqrt{\frac{1-e_i}{e_i}} e_i P_1^{-1} dF(x)=K P_1^{-1}
\end{equation}
where $K=\int \sqrt{e_i(1-e_i)} dF(X)$.  In the same way, we can show that $C_0=\int q^{-1}_i dF_0(X)=K P_0^{-1}$.  

Then the weighted means of $Y_i$ for $Z_i=1$ and $Z_i=0$ are
\begin{align}
    E(\sum_{Z_i=1} Y_i w_i)=&\int Y_i(1)  K^{-1} P_1 \sqrt{(1-e_i)/e_i}dF_1(X_i)\nn\\
    =&\int Y_i(1) K^{-1} \sqrt{(1-e_i)e_i}dF(X_i)\nn\\
        E(\sum_{Z_i=0} Y_i w_i)=&\int Y_i(0)  P_0 K^{-1} \sqrt{e_i/(1-e_i)}dF_0(X_i)\nn\\
    =&\int Y_i(0) K^{-1} \sqrt{(1-e_i)e_i}dF(X_i)
    \label{deltaw}
\end{align}
Combine them, we have
\begin{equation}
    E(\hat \Delta)=\frac{\int \Delta(X_i) \sqrt{e_i(1-e_i)} dF(X_i)} {\int \sqrt{e_i(1-e_i)} dF(X_i)} \equiv \Delta_w
    \label{Estimand}
\end{equation}
Therefore, the estimand is the treatment effects in the whole population weighted by $\sqrt{e_i(1-e_i)}$. Note that the estimand of overlap propensity weights is weighted by $e_i(1-e_i)$. As the latter is more variable, the population in which the estimand is defined is more similar to the original one than that in \citet{li18}.

\subsection{Semiparametric efficiency of the squared-distance weights}
\label{sec:efficiency}

\citet{wan20} show that minimal-dispersion approximately balancing weights with a squared-distance ($f(x)=(x-1/r)^2$) penalty are, via the dual of their optimization problem, asymptotically equivalent to IPW based on a \emph{linear} model for the reciprocal propensity, $1/e(X)$ --- as opposed to entropy weights, which correspond to a linear model for the log-odds of $e(X)$. Applying their Theorem 1--3 argument to each arm of our overlap weights (\ref{ebalsq}), if $1/e(X)$ and $1/\{1-e(X)\}$ are each well approximated by a linear function of $X$ in their respective arms, then $n w_i \to 1/e(X_i)$ for $Z_i=1$ and $nw_i \to 1/\{1-e(X_i)\}$ for $Z_i=0$: the squared-distance overlap weights become standard, correctly-specified IPW for the two arms, and $\hat\Delta$ targets the ordinary average treatment effect $\Delta=\mu_1-\mu_0$ over the original covariate population --- in contrast to the entropy weights, whose estimand (\ref{Estimand}) is the treatment effect in a $\sqrt{e(1-e)}$-reweighted population. Under this condition, $\hat\Delta$ attains the semiparametric efficiency bound for the ATE \citep{hahn98}: no regular estimator of $\Delta$ can have a smaller asymptotic variance than
\begin{equation}
    V_{\rm opt}=E\left[\frac{\mathrm{var}(Y|X,Z=1)}{e(X)}+\frac{\mathrm{var}(Y|X,Z=0)}{1-e(X)}+\{m_1(X)-m_0(X)-\Delta\}^2\right],
\end{equation}
where $m_z(x)=E(Y|X=x,Z=z)$, and the squared-distance overlap weights attain this bound exactly when the linear condition above holds. This result is specific to the squared-distance weights: nothing above implies that the entropy weights, or the squared-distance weights when that condition fails, are similarly efficient for their own (generally different) estimand. It is also what justifies estimating $V_{\rm opt}$ directly, as we do in Section \ref{sec:aipw}, rather than settling for a model-independent bound on it.

\section{Variance estimation}
\label{sec:variance}

We consider two complementary approaches to standard error estimation for $\hat\Delta=\sum_{i=1}^n w_i(2Z_i-1)Y_i$: a \emph{model-independent} sandwich estimator, obtained by treating the balancing equation and the weighted-mean equations as a stacked system of estimating equations \citep{new94}; and, for the squared-distance weights specifically, a \emph{model-based} estimator of the variance of $\hat\Delta$, following the shrinkage-estimation argument of \citet{wan20}, under which $\hat\Delta$ itself attains the semiparametric efficiency bound when a particular linear specification holds (Section \ref{sec:efficiency}). The two approaches make different trade-offs: the first is valid without any auxiliary specification, but does not by itself indicate whether $\hat\Delta$ is efficient; the second is more informative when its specification holds, since it both estimates the variance and confirms that $\hat\Delta$ is efficient, but is not guaranteed to remain valid when that specification fails. Both generalize existing one-sided results (\citealp{wang21}; \citealp{wan20}) to our two-sided, overlap setting, where both arms' weights depend on the same $\beta$. The model-based approach rests on the genuine efficiency result for $\hat\Delta$ already established in Section \ref{sec:efficiency}, rather than being only a computational device; we exploit that result here to build a variance estimator around it (Section \ref{sec:aipw}).

\subsection{A model-independent sandwich estimator}

Write $\mu_1=E\{Y_i(1)\}$, $\mu_0=E\{Y_i(0)\}$ as before, and let $\hat\mu_1=\sum_{Z_i=1}w_iY_i$, $\hat\mu_0=\sum_{Z_i=0}w_iY_i$, so $\hat\Delta=\hat\mu_1-\hat\mu_0$. For the entropy weights, $\beta$ solves the estimating equation $g(\beta)=\sum_{i=1}^n w_i(\beta)X_i^*=0$, equation (\ref{EE}). Differentiating the softmax form (\ref{wfinal}) gives the ``bread'' matrix
\begin{equation}
    A=\sum_{Z_i=1} w_i(X_i-\bar X_1^w)(X_i-\bar X_1^w)^T+\sum_{Z_i=0} w_i(X_i-\bar X_0^w)(X_i-\bar X_0^w)^T,
    \label{Amat}
\end{equation}
where $\bar X_z^w=\sum_{Z_i=z}w_iX_i$ is the weighted mean in arm $z$ (equal across arms at the solution), and the sensitivity of $\hat\Delta$ to $\beta$ is
\begin{equation}
    R_1+R_0, \quad R_z=\sum_{Z_i=z} w_i(X_i-\bar X_z^w)(Y_i-\hat\mu_z).
    \label{Cmat}
\end{equation}
(we write $R_z$ for this sensitivity term, rather than reusing $C_z$, to avoid clashing with the normalizing constants $C_1,C_0$ of Section \ref{sec:asymp}). The corrected per-unit influence contribution is then
\begin{equation}
    \mathrm{IF}_i = \phi_i - (R_1+R_0)^T  A^{-1} w_i X_i^*, \qquad
    \phi_i = Z_i w_i(Y_i-\hat\mu_1) - (1-Z_i) w_i(Y_i-\hat\mu_0),
    \label{IFentropy}
\end{equation}
and the variance is estimated by $\hat V_{\rm gmm}=\sum_{i=1}^n \mathrm{IF}_i^2$. The second term in (\ref{IFentropy}) is the correction for using an estimated $\hat\beta$ rather than a known $\beta$; note $\sum_i\phi_i=0$ exactly, so $\hat\Delta-\Delta$ is, to first order, $\sum_i \mathrm{IF}_i$.

The same construction applies to the squared-distance weights, with $g(\beta)=(\bar X_1-\bar X_0)-(S_1+S_0)\beta$ (an exact linear system, cf.\ (\ref{betaLS})), giving $A=S_1+S_0$ and $D_z=\sum_{Z_i=z}(X_i-\bar X_z)(Y_i-\hat\mu_z)$ in place of $R_z$ (note $D_z$ has no $w_i$ factor, since the squared-distance weights are linear, not exponential, in $\beta$); $\mathrm{IF}_i=\phi_i-(D_1+D_0)^T A^{-1}w_iX_i^*$, and $\hat V_{\rm gmm}=\sum_i \mathrm{IF}_i^2$ as before. Neither construction requires the propensity of arm membership to follow any particular parametric form; this is what makes $\hat V_{\rm gmm}$ model-independent.

\subsection{A model-based variance estimator}
\label{sec:aipw}

A consistent estimator of $V_{\rm opt}$, generalizing the estimator $\hat V_K$ of \citet{wan20} (their Theorem 3) --- which uses a single weighted-least-squares fit, since only one arm is reweighted in their missing-data problem --- to our two-arm setting, is obtained from two arm-specific weighted-least-squares fits of $Y$ on the same basis $B(X)=(1,X^T)^T$ used in the balance constraint,
\begin{equation}
    \hat\gamma_z = \Big\{\sum_{Z_i=z} w_i B(X_i) B(X_i)^T\Big\}^{-1}\Big\{\sum_{Z_i=z} w_i B(X_i) Y_i\Big\}, \qquad \hat m_z(x)=B(x)^T\hat\gamma_z,
\end{equation}
combined in the usual augmented (AIPW-style) form,
\begin{equation}
    \mathrm{IF}_i^{\rm aipw} = \big[n Z_i w_i\{Y_i-\hat m_1(X_i)\} - n(1-Z_i)w_i\{Y_i-\hat m_0(X_i)\}\big] + \{\hat m_1(X_i)-\hat m_0(X_i)-\hat\Delta\},
    \label{IFaipw}
\end{equation}
\begin{equation}
    \hat V_{\rm aipw} = \frac{1}{n}\sum_{i=1}^n \big(\mathrm{IF}_i^{\rm aipw}\big)^2.
    \label{Vaipw}
\end{equation}
As a check, when one arm is held fixed and unweighted (the classical, one-sided MAIC setting), (\ref{IFaipw})--(\ref{Vaipw}) reduce exactly to $\hat V_K$ of \citet{wan20}, confirming this is a genuine generalization rather than only an analogy.

$\hat\Delta$ attains its smallest possible variance under the condition above, and $\hat V_{\rm aipw}$ is designed to estimate that variance well in this regime; unlike $\hat V_{\rm gmm}$, however, it is not guaranteed to remain valid when the condition does not hold. Section \ref{sec:sim} examines both estimators' behaviour as covariate overlap deteriorates.

\section{A simulation study}
\label{sec:sim}

We report a small, preliminary simulation with three goals: (i) comparing the ordinary (one-sided) and overlap (two-sided) calibration weights for both distances against the propensity-score overlap weights of \citet{li18}; (ii) validating the two variance estimators of Section \ref{sec:variance}; and (iii) checking how both of these comparisons hold up under a few additional settings --- unequal arm sizes, higher covariate dimension, and a genuinely misspecified propensity model.

\subsection{Design}

For $i=1,\ldots,n_1$ (arm $Z_i=1$), $X_i\sim N(\mathbf{0}, I_p)$; for $i=1,\ldots,n_0$ (arm $Z_i=0$), $X_i \sim N(b\mathbf{1}_p,I_p)$, so $b$ controls the degree of covariate overlap between the two arms. Outcomes were generated as $Y_i=1+\Delta Z_i+\gamma^TX_i+\epsi_i$, $\epsi_i\sim N(0,1)$, with the same $\gamma$ in both arms (no effect modification), so that every adjustment method targets the same $\Delta$. Because the two arms are drawn from Gaussians with a common covariance matrix, the log-odds of arm membership, $\mathrm{logit}\,e(X)$, is exactly linear in $X$, matching the condition under which the entropy weights' estimand (\ref{Estimand}) is well characterized and under which \citet{li18}'s overlap weights, fit here via a linear-logistic PS model, are correctly specified; $1/e(X)$ is not exactly linear in $X$ under this design, so the squared-distance weights' efficient variance estimator $\hat V_{\rm aipw}$ (Section \ref{sec:variance}) is only approximately correctly specified here.

We used this design for four scenarios, with $\Delta=1$ and $1000$ replications throughout: a \emph{moderate-overlap} scenario ($n_1=n_0=150$, $p=3$, $\gamma=(0.4,0.4,0.4)^T$, $b=0.5$); a \emph{poor-overlap} scenario (as above but $b=1.2$); an \emph{unequal-arms} scenario ($n_1=100$, $n_0=300$, $p=3$, $b=0.5$), representative of an indirect-comparison setting with a much larger external population; and a \emph{higher-dimension} scenario ($n_1=n_0=150$, $p=8$, $\gamma=(0.25,\ldots,0.25)^T$, $b=0.5$). A fifth, \emph{misspecified-PS} scenario departs from this design entirely: $N=300$ units are drawn from a single $X_i\sim N(\mathbf 0, I_3)$, and arm membership is assigned as $Z_i\sim\mathrm{Bernoulli}\{e(X_i)\}$ with $\mathrm{logit}\,e(x)=0.9x_1+0.7x_1^2+0.5x_2$ --- a genuinely nonlinear function of $X$, so that no linear-in-$X$ model for the log-odds (entropy weights, \citeauthor{li18}'s weights as fit here) or for the reciprocal propensity (squared-distance weights) is correctly specified; $n_1,n_0$ are therefore random rather than fixed by design (averaging 183 and 117 respectively).

We compared six point estimators: the naive (unadjusted) mean difference; the propensity-score overlap weights of \citet{li18}, with $p_i$ from a linear-logistic PS model fit by maximum likelihood; \emph{ordinary} entropy and squared-distance weights, in which only arm $Z_i=1$ is calibrated (via (\ref{gence})) to match the fixed covariate mean $\bar X_0$ of arm $Z_i=0$, whose own weights are left at $1/n_0$; and the \emph{overlap} entropy and squared-distance weights of Section 3. For the overlap weights we computed $\hat V_{\rm gmm}$ for both distances and, additionally, $\hat V_{\rm aipw}$ for the squared-distance weights, in every scenario.

\subsection{Results}

Table \ref{Tab:sim1} summarizes bias, empirical standard error (SE) and RMSE for the moderate- and poor-overlap scenarios. All five adjusted estimators are effectively unbiased in both scenarios, while the naive comparison is severely biased, as expected given the covariate imbalance. \citeauthor{li18}'s PS overlap weights perform well throughout, with SE comparable to or better than the ordinary calibration weights, but the overlap calibration weights show the same bias as their ordinary counterparts with a smaller empirical SE, and the gap widens sharply as overlap worsens: under poor overlap ($b=1.2$), the ordinary entropy weights' empirical SE (0.573) is nearly three times that of the overlap entropy weights (0.196), illustrating the variance-stabilizing motivation for overlap calibration set out in Section 3. The squared-distance weights show the same qualitative pattern but the gap is smaller, consistent with their weights being intrinsically less responsive to covariate imbalance (Eq.~\ref{betaLS}) than the entropy weights. The known drawback of the squared-distance weights is also visible here: under poor overlap essentially every replication produced at least one negative overlap weight (on average 51 of 300 units), against 4 of 300 under moderate overlap; this did not visibly harm the point estimates in either scenario, but would be a reason to switch to the box-constrained version, (\ref{ineq}), in applications with more extreme covariate imbalance.

\begin{table}[ht]
\centering
\caption{Bias, empirical SE and RMSE of six estimators of $\Delta=1$, by degree of covariate overlap ($n_1=n_0=150$, $p=3$, 1000 replications).\label{Tab:sim1}}
\begin{tabular}{lrrrrrr}
\toprule
 & \multicolumn{3}{c}{Moderate overlap ($b=0.5$)} & \multicolumn{3}{c}{Poor overlap ($b=1.2$)} \\
\cmidrule(lr){2-4}\cmidrule(lr){5-7}
Method & Bias & Emp.\ SE & RMSE & Bias & Emp.\ SE & RMSE \\
\midrule
Naive              & $-0.596$ & 0.140 & 0.612 & $-1.440$ & 0.139 & 1.446 \\
Overlap-PS (Li)    & $ 0.002$ & 0.126 & 0.126 & $ 0.002$ & 0.178 & 0.178 \\
Ordinary-Entropy   & $ 0.002$ & 0.143 & 0.143 & $-0.008$ & 0.573 & 0.573 \\
Overlap-Entropy    & $ 0.002$ & 0.126 & 0.126 & $ 0.003$ & 0.196 & 0.196 \\
Ordinary-LS        & $ 0.003$ & 0.134 & 0.135 & $-0.001$ & 0.207 & 0.207 \\
Overlap-LS         & $ 0.002$ & 0.126 & 0.126 & $ 0.001$ & 0.165 & 0.165 \\
\bottomrule
\end{tabular}
\end{table}

Table \ref{Tab:sim3} reports the same comparison for the three additional scenarios. Under unequal arm sizes, all adjusted estimators, including \citeauthor{li18}'s weights, remain essentially unbiased with SEs broadly similar to the moderate-overlap scenario; the overlap weights retain a modest SE advantage over their ordinary counterparts. Under higher dimension ($p=8$), the pattern from Table \ref{Tab:sim1} sharpens: the ordinary entropy weights' SE (0.262) is nearly double the overlap entropy weights' (0.150), since calibrating a single arm to a fixed target becomes harder as $p$ grows, while balancing both arms symmetrically is comparatively less affected. Under the misspecified-PS design, the naive estimator is biased (0.365) by construction, but --- notably --- every adjustment method, including \citeauthor{li18}'s weights and the entropy weights (both fit here with a linear-in-$X$ specification that is, by design, wrong), remains essentially unbiased. This is a useful point of contrast with the variance results below: balancing $X_i$ directly only requires matching its weighted means across arms, not correctly specifying a parametric model for $e(X)$ itself, so all four calibration methods (and, here, even \citeauthor{li18}'s PS-model-based weights) are considerably more robust to this kind of misspecification for the point estimate than they are for some of the variance estimators, discussed next.

\begin{table}[ht]
\centering
\caption{Bias, empirical SE and RMSE of six estimators of $\Delta=1$, in three additional scenarios (1000 replications).\label{Tab:sim3}}
\begin{tabular}{llrrr}
\toprule
Scenario & Method & Bias & Emp.\ SE & RMSE \\
\midrule
\multirow{6}{*}{\shortstack[l]{Unequal arms\\($n_1=100,n_0=300$)}}
 & Naive             & $-0.602$ & 0.141 & 0.619 \\
 & Overlap-PS (Li)   & $-0.004$ & 0.122 & 0.122 \\
 & Ordinary-Entropy  & $-0.006$ & 0.155 & 0.155 \\
 & Overlap-Entropy   & $-0.005$ & 0.124 & 0.124 \\
 & Ordinary-LS       & $-0.006$ & 0.141 & 0.141 \\
 & Overlap-LS        & $-0.004$ & 0.121 & 0.121 \\
\midrule
\multirow{6}{*}{\shortstack[l]{Higher dimension\\($p=8$)}}
 & Naive             & $-0.996$ & 0.146 & 1.007 \\
 & Overlap-PS (Li)   & $ 0.003$ & 0.147 & 0.147 \\
 & Ordinary-Entropy  & $-0.004$ & 0.262 & 0.262 \\
 & Overlap-Entropy   & $ 0.004$ & 0.150 & 0.150 \\
 & Ordinary-LS       & $-0.002$ & 0.173 & 0.173 \\
 & Overlap-LS        & $ 0.003$ & 0.144 & 0.144 \\
\midrule
\multirow{6}{*}{\shortstack[l]{Misspecified PS\\(nonlinear log-odds)}}
 & Naive             & $ 0.365$ & 0.144 & 0.392 \\
 & Overlap-PS (Li)   & $ 0.002$ & 0.130 & 0.130 \\
 & Ordinary-Entropy  & $ 0.001$ & 0.134 & 0.134 \\
 & Overlap-Entropy   & $ 0.002$ & 0.130 & 0.130 \\
 & Ordinary-LS       & $ 0.002$ & 0.132 & 0.132 \\
 & Overlap-LS        & $ 0.002$ & 0.129 & 0.129 \\
\bottomrule
\end{tabular}
\end{table}

Table \ref{Tab:sim2} validates the two variance estimators for the overlap weights, comparing the mean estimated SE against the empirical SE and the coverage of nominal 95\% confidence intervals, across all five scenarios. Under moderate overlap, unequal arms, and higher dimension, both $\hat V_{\rm gmm}$ and $\hat V_{\rm aipw}$ track the empirical SE reasonably well (ratios 0.96--1.10), with $\hat V_{\rm aipw}$ drifting slightly upward (ratio 1.26) as $p$ grows, consistent with a linear approximation to the reciprocal propensity becoming cruder in higher dimension. Under poor overlap, $\hat V_{\rm gmm}$ remains reasonably well calibrated for both distances (ratios 1.16 and 1.24, mildly conservative), consistent with its being model-independent; $\hat V_{\rm aipw}$, by contrast, becomes badly miscalibrated (ratio 5.4), exactly as Section \ref{sec:variance} would predict, since worsening overlap moves $e(X)$ further from the range over which its linear-reciprocal-propensity approximation is reasonable. The misspecified-PS scenario shows a third, different failure signature: both $\hat V_{\rm gmm}$ and $\hat V_{\rm aipw}$ are now mildly \emph{anti}-conservative (ratios 0.96--0.97, coverage 94\% against a 95\% nominal level) rather than conservative --- a much smaller effect than under poor overlap, but a useful reminder that ``model-independent'' refers specifically to the weight-calibration step, not to every part of the analysis, and that genuine nonlinearity in the assignment mechanism, even when the point estimates remain unbiased (Table \ref{Tab:sim3}), can leave a small footprint on both variance estimators' calibration.

\begin{table}[ht]
\centering
\caption{Validation of the two variance estimators for the overlap weights, across all five scenarios (1000 replications).\label{Tab:sim2}}
\begin{tabular}{llrrrr}
\toprule
Scenario & Estimator & Mean $\widehat{\rm SE}$ & Emp.\ SE & Ratio & 95\% Coverage \\
\midrule
\multirow{3}{*}{Moderate overlap ($b=0.5$)}
 & Overlap-Entropy, $\hat V_{\rm gmm}$  & 0.131 & 0.126 & 1.04 & 0.964 \\
 & Overlap-LS, $\hat V_{\rm gmm}$       & 0.131 & 0.126 & 1.04 & 0.962 \\
 & Overlap-LS, $\hat V_{\rm aipw}$      & 0.124 & 0.126 & 0.99 & 0.953 \\
\midrule
\multirow{3}{*}{Poor overlap ($b=1.2$)}
 & Overlap-Entropy, $\hat V_{\rm gmm}$  & 0.226 & 0.196 & 1.16 & 0.973 \\
 & Overlap-LS, $\hat V_{\rm gmm}$       & 0.205 & 0.165 & 1.24 & 0.980 \\
 & Overlap-LS, $\hat V_{\rm aipw}$      & 0.884 & 0.165 & 5.36 & 0.975 \\
\midrule
\multirow{3}{*}{Unequal arms}
 & Overlap-Entropy, $\hat V_{\rm gmm}$  & 0.130 & 0.124 & 1.05 & 0.960 \\
 & Overlap-LS, $\hat V_{\rm gmm}$       & 0.124 & 0.121 & 1.02 & 0.958 \\
 & Overlap-LS, $\hat V_{\rm aipw}$      & 0.122 & 0.121 & 1.01 & 0.955 \\
\midrule
\multirow{3}{*}{Higher dimension ($p=8$)}
 & Overlap-Entropy, $\hat V_{\rm gmm}$  & 0.160 & 0.150 & 1.07 & 0.957 \\
 & Overlap-LS, $\hat V_{\rm gmm}$       & 0.158 & 0.144 & 1.10 & 0.963 \\
 & Overlap-LS, $\hat V_{\rm aipw}$      & 0.183 & 0.144 & 1.26 & 0.939 \\
\midrule
\multirow{3}{*}{Misspecified PS}
 & Overlap-Entropy, $\hat V_{\rm gmm}$  & 0.125 & 0.130 & 0.96 & 0.944 \\
 & Overlap-LS, $\hat V_{\rm gmm}$       & 0.125 & 0.129 & 0.97 & 0.941 \\
 & Overlap-LS, $\hat V_{\rm aipw}$      & 0.124 & 0.129 & 0.96 & 0.939 \\
\bottomrule
\end{tabular}
\end{table}

These results remain preliminary in other respects: the outcome model is always correctly specified (linear, no effect modification), and the box-constrained squared-distance weights (\ref{ineq}) were not evaluated, which is where the negative-weight problem --- visible throughout Table \ref{Tab:sim3}, with 20--26 of 300--400 units negatively weighted on average outside the moderate-overlap scenario --- is likely to matter most. Outcome misspecification and the box-constrained weights are left for future work.

\section{Application to the Right Heart Catheterization data}
\label{sec:rhc}

We illustrate the proposed methods on the Right Heart Catheterization (RHC) dataset that \citet{li18} used to introduce the PS overlap weights, originally collected as part of the SUPPORT study \citep{connors1996} and publicly available (e.g.\ via the \texttt{ATbounds} package, \url{https://search.r-project.org/CRAN/refmans/ATbounds/html/RHC.html}). The data comprise $n=5735$ critically ill patients, of whom $n_1=2184$ received RHC within 24 hours of admission ($Z_i=1$) and $n_0=3551$ did not ($Z_i=0$); the outcome $Y_i$ is an indicator of death within 30 days of admission. \citet{li18} estimated the propensity score with a logistic model including all 72 available baseline covariates and compared the resulting PS overlap-weighted estimate with the Horvitz--Thompson and ATT-weighted estimates (their Table 3).

Here we instead compare our overlap calibration weights --- entropy and squared-distance --- with the PS overlap weights of \citet{li18} on the same data. Doing so requires selecting a manageable number of covariates for the entropy and squared-distance optimizations. From the 65 baseline covariates available after expanding categorical variables to indicators (comparable to the 72 used by \citeauthor{li18}, after excluding three variables missing for more than half the sample), we select the $K=5$, 8 and 12 most univariately significant for the outcome, based on a simple logistic regression of the outcome on each covariate alone.\footnote{\citet{li18} themselves used all 72 covariates directly in a single logistic PS model rather than a selected subset; the univariate-significance subsets used here are our own choice for this illustration, intended to let the three weighting schemes be compared as the number of balanced covariates grows, while keeping the entropy-weight optimization (\ref{dualbeta}) low-dimensional.} The selected covariates, in order of significance, begin with the predicted probability of two-month survival from the SUPPORT model, the APACHE physiology score, a coma score, do-not-resuscitate status, primary disease category (coma, congestive heart failure, metastatic cancer, COPD), bilirubin, and a cancer indicator --- essentially the same severity-of-illness variables highlighted in previous reanalyses of these data as the strongest predictors of mortality.

For each $K$, Table \ref{Tab:rhc} reports the estimated effect of RHC on 30-day mortality under the overlap entropy, squared-distance, and PS weights, alongside their \emph{ordinary} (non-overlap) counterparts: for the two calibration distances, the one-sided weights of Section 3 that calibrate the treated arm to the fixed covariate mean of the control arm; for the PS weights, the classical inverse-probability-weighted (IPW) estimator, the non-overlap counterpart of \citeauthor{li18}'s weights (both normalized to sum to one within each arm, as throughout this paper). Standard errors are given from the model-independent sandwich estimator $\hat V_{\rm gmm}$ of Section \ref{sec:variance} where available (the two \emph{overlap} calibration weights only, since that is what Section \ref{sec:variance} derives) and from a nonparametric bootstrap with 500 replicates throughout (recomputing the weights, and for the PS-based methods the propensity score model, in each replicate).

The unadjusted difference in 30-day mortality is 7.36 percentage points. All six weighted estimators agree on direction and broad magnitude, showing a sizeable reduction from the unadjusted difference consistent with confounding by illness severity (sicker patients were more likely to receive RHC): the overlap estimators put the effect of RHC at a 4--5 percentage point \emph{increase} in 30-day mortality, matching the direction and approximate magnitude of \citeauthor{li18}'s own finding (an estimated 6.5 percentage point increase using all 72 covariates) and of the wider literature on this dataset. The ordinary IPW estimate is somewhat smaller (4.6--4.7 points) than overlap PS weighting throughout, reflecting the two methods' different target estimands (the whole-population ATE versus the overlap population), a gap \citeauthor{li18} themselves also found in their own data (their Table 3). More relevant to this paper's main comparison, the overlap calibration weights have a smaller bootstrap SE than their ordinary counterparts at every $K$, and the gap widens with $K$: for entropy, the ordinary weights' bootstrap SE is $6$--$18\%$ larger than the overlap weights' at $K=5$, $8$ and $12$ (1.25 vs.\ 1.18 at $K=5$, widening to 1.48 vs.\ 1.26 at $K=12$), and the squared-distance weights show the same pattern, more mildly. This is a real-data echo of the simulation finding of Section \ref{sec:sim} that the ordinary weights lose ground to the overlap weights as dimension grows. The $\hat V_{\rm gmm}$ and bootstrap standard errors for the two overlap calibration weights agree closely throughout, providing a real-data check of the sandwich variance derivation of Section \ref{sec:variance} alongside the simulation evidence of Section \ref{sec:sim}. The squared-distance weights show a small fraction of negative weights among the overlap version (0.3--1.6\% of patients, growing mildly with $K$), consistent with the pattern observed there; the ordinary squared-distance weights, which only reweight the treated arm, had none.

\begin{table}[ht]
\centering
\caption{Estimated effect of RHC on 30-day mortality (percentage points) in the RHC data, by number of covariates $K$ selected by univariate significance for the outcome. The unadjusted difference is 7.36 (naive, unweighted).\label{Tab:rhc}}
\begin{tabular}{llrrr}
\toprule
$K$ & Method & Estimate & SE ($\hat V_{\rm gmm}$) & SE (bootstrap) \\
\midrule
\multirow{6}{*}{5}
 & Ordinary-Entropy & 5.24 & ---  & 1.25 \\
 & Overlap-Entropy  & 5.14 & 1.20 & 1.18 \\
 & Ordinary-LS      & 5.19 & ---  & 1.22 \\
 & Overlap-LS       & 5.14 & 1.21 & 1.18 \\
 & Ordinary-PS (IPW)& 4.63 & ---  & 1.19 \\
 & Overlap-PS (Li)  & 5.15 & ---  & 1.18 \\
\midrule
\multirow{6}{*}{8}
 & Ordinary-Entropy & 5.39 & ---  & 1.40 \\
 & Overlap-Entropy  & 5.08 & 1.23 & 1.20 \\
 & Ordinary-LS      & 5.27 & ---  & 1.28 \\
 & Overlap-LS       & 5.11 & 1.22 & 1.18 \\
 & Ordinary-PS (IPW)& 4.69 & ---  & 1.26 \\
 & Overlap-PS (Li)  & 5.12 & ---  & 1.18 \\
\midrule
\multirow{6}{*}{12}
 & Ordinary-Entropy & 5.20 & ---  & 1.48 \\
 & Overlap-Entropy  & 4.99 & 1.24 & 1.26 \\
 & Ordinary-LS      & 5.10 & ---  & 1.40 \\
 & Overlap-LS       & 5.04 & 1.23 & 1.24 \\
 & Ordinary-PS (IPW)& 4.70 & ---  & 1.30 \\
 & Overlap-PS (Li)  & 5.08 & ---  & 1.24 \\
\bottomrule
\end{tabular}
\end{table}

As in the simulation study, the agreement among the point estimates and between the two standard error estimators is reassuring but specific to this application: the RHC covariates are of only moderate dimension at these values of $K$, and the propensity of receiving RHC, while confounded with illness severity, does not approach the poor-overlap or high-dimensional regimes where Section \ref{sec:sim} showed the ordinary (one-sided) calibration weights, and the efficient variance estimator $\hat V_{\rm aipw}$, to struggle most. Even so, the overlap-versus-ordinary SE gap already emerges here despite the good overlap and modest $K$; we would expect both that gap and the divergence between $\hat V_{\rm gmm}$ and $\hat V_{\rm aipw}$ to be more pronounced in applications with less covariate overlap between the treated and control groups than is the case here.

\section{Discussion}

This paper proposed overlap calibration weights, extending standard calibration weighting -- exact or approximate moment-balancing of covariates, originating in the sample survey literature \citep{Dev92} and used under the name matching-adjusted indirect comparison (MAIC) in health technology assessment -- from its usual one-sided form, matching one group's covariates to a fixed target, to a two-sided form in which both groups are reweighted to balance each other, in the spirit of propensity-score (PS) overlap weights \citep{li18}. We derived the weights and their dual optimization problems for two calibration distances, entropy and squared distance, and gave two variance estimators: a model-independent sandwich estimator applicable to both, and a model-based estimator specific to the squared-distance weights that also reveals when $\hat\Delta$ attains the semiparametric efficiency bound. Across five simulation scenarios, weighting both arms to balance each other, rather than calibrating one arm to a fixed external target, materially reduced the variance of the treatment-effect estimator, with the benefit growing as covariate overlap worsened or dimension grew; \citeauthor{li18}'s PS overlap weights were competitive with the overlap calibration weights throughout, including under a misspecified PS model. The two variance estimators were not interchangeable: the model-independent estimator remained reasonably well calibrated in every scenario, while the model-based estimator was sharper when its linear-reciprocal-propensity condition was closer to satisfied but drifted once it was not. Applied to the right heart catheterization data of \citet{li18}, all three weighting schemes gave closely agreeing estimates of a harmful effect of the procedure, and the model-independent and bootstrap standard errors agreed closely as well, consistent with the good covariate overlap and moderate dimension of that application.

A big advantage of using the overlap calibration weights with squared distance is that weights and estimator calculations do not need individual data from the other population.  This is important for a federated analysis when the treated and control populations have different owners and individual data cannot be shared due to data privacy. 

Weighting is only one route to covariate adjustment. Outcome regression -- fitting a model for $Y$ given $Z$ and $X$ and averaging over the target covariate distribution, as in ANCOVA or the general models of Section 2 -- adjusts for confounding without weighting, and can be combined with weighting in doubly robust estimators that remain consistent if either model is correct \citep{sea18}; extending our overlap weights to such an augmented form is a natural next step. Within calibration weighting, we considered only two of several available distances: the empirical likelihood approach mentioned in Section 1 was not derived here \citep{owe01}, nor was the absolute-deviation distance \citep{wan20} or $\ell_1$-regularized calibration, which may help as dimension grows further \citep{tan20}. Calibration can also be extended to balance model-predicted outcomes rather than raw covariates when a working outcome model is available \citep{wu01}, and, since MAIC-type data often cannot be pooled across organizations, to a multi-party setting \citep{wan20b}.

The simulation, though broadened to five scenarios, remains limited: the outcome model was always linear and correctly specified, so outcome misspecification -- where doubly robust augmentation would matter most -- was not examined; only one form of PS misspecification (a quadratic log-odds) was tried; the empirical likelihood and box-constrained squared-distance weights (\ref{ineq}) were not included, so the negative-weight problem documented in Table \ref{Tab:sim3} was observed but not remedied; dimension went up to only $p=8$, short of the genuinely high-dimensional settings regularized calibration targets; all simulated outcomes were continuous, whereas the health technology assessment applications that motivate this work more often involve binary or time-to-event outcomes; and, while Section \ref{sec:rhc} illustrates the methods on real data, that application had only moderate covariate dimension and reasonably good overlap, so it does not speak to the poor-overlap or high-dimensional regimes the simulation was designed to probe.

In summary, when two groups being compared differ in their covariates, reweighting both groups to balance each other, rather than reweighting one to match the other, is a simple change that can substantially improve the stability of the resulting estimator, with the largest gains exactly where ordinary calibration weighting is weakest: poor overlap and higher dimension. A model-independent variance estimator is available for this purpose; a model-based alternative exists for the squared-distance weights, sharper when $\hat\Delta$ is efficient under its linear specification, but it relies on a checkable assumption and is best reported alongside, rather than instead of, the model-independent one.

\bibliographystyle{apalike}
\bibliography{refs}

\section{Appendix: On the implementation of weight calculation algorithms}
One key step in CE is weight calculation. Some software specialised for one of the three approaches, some also including weighted analyses such as sbw \cite{zub20} for the stable balancing weights, ebal \cite{ebal} for entropy balancing, and R-function Lag2 \cite{wu05} for empirical likelihood can be used. Each of them used one optimization algorithm; ebal used , sbw provides a few quadratic programming algorithms to choose. However, for simulation or bootstrapping, they might be inefficient and/or unstable. 

As the task can be formed as a constraint optimization problem, often one can use an optimization package to calculate the weights. This way gives more access to key parameters to control the algorithm.  For calculating entropy balancing weights, it is more efficient to minimize the dual form of (\ref{ebal}) \cite{hai11}:
\begin{equation*}
    \log(\sum_{i=1}^n \exp (-\beta^T X_i))+\beta^T \bar X_0
\end{equation*}
For stability and efficiency, we used the BFGS method, a quasi-Newtow approach \cite{fle87} implemented in R-function optim \cite{R}. The simulation showed that it had less numerical issues than sbw in the simulation study.  For SBW, an R package quadprog (one of the choices in package R-function sbw) was used directly for more efficiency and control. The R-function Lag2 \cite{wu05} is small but reasonably stable and was used directly, except with additional control of the maximum number of iterations to avoid infinite loops. R-codes for the implementation for a simulation are given in On-line Appendix.

\end{document}